\documentclass[12pt]{article}
\usepackage[sectionbib]{natbib}

\usepackage{array,epsfig,fancyheadings,rotating}
\usepackage[]{hyperref}
\usepackage{sectsty, secdot}
\sectionfont{\fontsize{12}{14pt plus.8pt minus .6pt}\selectfont}
\subsectionfont{\fontsize{12}{14pt plus.8pt minus .6pt}\selectfont}

\usepackage{amsmath}
\usepackage{amssymb}
\usepackage{amsfonts}
\usepackage{multirow}
\usepackage{amsthm}

\usepackage[T1]{fontenc}
\usepackage[utf8]{inputenc}
\usepackage{graphicx}
\usepackage{booktabs}
\usepackage{caption}
\usepackage{subcaption}
\usepackage{float}
\usepackage{etoolbox}
\usepackage{threeparttable} 
\usepackage{algorithm}
\usepackage{algorithmic}
\usepackage{enumerate}
\usepackage{comment}
\usepackage{diagbox}
\usepackage{xcolor}
\IfFileExists{xurl.sty}{\usepackage{xurl}}{}
\usepackage{cleveref}
\crefname{figure}{Figure}{Figures}
\crefname{table}{Table}{Tables}

\newtheorem{theorem}{Theorem}

\theoremstyle{definition}

\newcommand{\anon}{1}

\fancypagestyle{SSfirst}{
    \fancyhf{}
    \lhead{\footnotesize\rm }
    \cfoot{}
    
}

\begin{document}

\thispagestyle{SSfirst}

\renewcommand{\baselinestretch}{2}

\raggedbottom


\renewcommand{\thefootnote}{}
$\ $\par


\fontsize{12}{14pt plus.8pt minus .6pt}\selectfont \vspace{0.8pc}
\centerline{\large\bf OPTIMAL MODEL AVERAGING UNDER TRANSFER LEARNING}
\vspace{2pt}
\centerline{\large\bf FOR PARTIAL FUNCTIONAL LINEAR MODELS}
\vspace{.4cm}
\if1\anon
\centerline{Xing Zhang$^{1}$, Rong Zhu$^{1}$ and Guohua Zou$^{2}$}
\vspace{.4cm}
\centerline{\it $^{1}$Beijing Institute of Technology and $^{2}$Capital Normal University}
\fi
\vspace{.55cm} \fontsize{9}{11.5pt plus.8pt minus.6pt}\selectfont


\begin{quotation}
\noindent {\it Abstract:}
We study target-domain prediction with scalar and functional covariates when auxiliary data are available from multiple heterogeneous source domains. Because functional covariates may admit domain-specific spectral representations, directly transferring complete source-domain fits can be inappropriate.
We develop a partial-transfer model averaging method that transfers source-domain parametric information while retaining the target-specific functional component. A $K$-fold cross-validation criterion is proposed to
adaptively regulate knowledge transfer, allowing informative sources to receive higher weights without preliminary source screening. Theoretical analysis accommodates domain-specific functional truncation and establishes the asymptotic optimality under target
model misspecification and consistency of the weight estimator for parametrically informative
source models under correct specification. Extensive simulations and
an empirical analysis of a wine data set demonstrate the superior predictive
performance and robustness of the proposed method.

\vspace{9pt}
\par
\end{quotation}\par

\def\thefigure{\arabic{figure}}
\def\thetable{\arabic{table}}

\renewcommand{\theequation}{\thesection.\arabic{equation}}
\makeatletter\@addtoreset{equation}{section}\makeatother

\fontsize{12}{14pt plus.8pt minus .6pt}\selectfont


\section{Introduction}
Prediction with mixed-type data containing both scalar and functional
covariates arises naturally in many modern applications. 
The partial functional linear model provides a flexible framework for such data by combining finite-dimensional parametric effects with infinite-dimensional functional components. 
Since the concept of functional data analysis was introduced by \citet{Ramsay_1982}, extensive research has been devoted to this class of models. 
For instance, \citet{M2005Generalized} proposed a generalized functional linear regression model based on quasi-likelihood estimation and truncated Karhunen--Lo\`eve expansion, and established asymptotic tests and simultaneous confidence bands for the parametric component. \citet{2009Partial} developed a principal-component-based estimation method for partial functional linear models, deriving asymptotic normality for the finite-dimensional parameters and the $L_2$ convergence rate for the functional coefficients. 
\citet{Dehan2016Partially} introduced a regularized framework for multiple functional predictors and ultra-high-dimensional scalar covariates, combining functional principal component truncation with SCAD penalization and establishing estimation consistency, the oracle property, and asymptotic normality. 
\citet{2020Partially} subsequently proposed a reproducing kernel Hilbert space approach that avoids explicit reliance on functional principal components, establishing asymptotic normality for the linear component and convergence rates for the functional component, with faster rates under stronger smoothness conditions. 
Functional data analysis has been comprehensively surveyed in monographs, like \citet{horvath2012inference} and \citet{hsing2015theoretical}. 
A rich body of supplementary literature further establishes nonparametric frameworks tailored to functional data, covering kernel and local polynomial smoothing \citep{yao2005functional,hall2006properties,zhang2016from}, alongside an extensive suite of spline methodologies  \citep{rice2001nonparametric,yao2006penalized,paul2009consistency,cai2011optimal}.

Supervised learning typically requires sufficient labeled data, which are often scarce in applications such as biomedical research due to ethical constraints, high collection costs, and data silos. While modern multi-source data offer opportunities to alleviate this limitation, direct pooling across domains may be inappropriate because of distributional heterogeneity, privacy concerns, or incompatible data formats. Transfer learning therefore seeks to improve target-domain performance by borrowing useful information from related source domains and has attracted growing attention in statistics and machine learning. For example, transfer learning has been widely applied in medical and biological research \citep{hajiramezanali2018bayesian,2019Horizontal}, natural language processing \citep{2007Frustratingly}, and recommendation systems \citep{2013Transfer}, among other fields.

In recent years, numerous studies on transfer learning have emerged across diverse statistical settings. \citet{2021Predicting} studied high-dimensional transfer learning with limited target data and abundant proxy samples, proposing a two-stage estimator under a sparse bias assumption. They established upper and lower bounds for the estimation error and showed that substantially fewer target observations can be required to achieve comparable prediction accuracy. \citet{2022Transfer} developed Oracle and data-driven Trans-Lasso procedures for high-dimensional linear regression. The Oracle version attains minimax optimal rates when informative sources are known, while the data-driven version adaptively identifies transferable sources through sample splitting and Q-aggregation and accommodates heterogeneous designs. For high-dimensional generalized linear models, \citet{2023Transfer} proposed the two-stage Trans-GLM framework with an algorithm-agnostic transferable source detection procedure. In semiparametric regression, \citet{2024Representation} introduced a shared-representation transfer learning framework in which domain-specific parameters capture cross-domain heterogeneity; they established consistency and asymptotic normality and employed deep neural networks to approximate the shared representation. In addition, several related works over the past few years have investigated parameter-sharing structures within regression frameworks \citep{gao2014transfer,chen2015data,li2024estimation,zhao2026residual}. A closely related but distinct paradigm for transfer learning is multi-task learning \citep{caruana1997multitask}, where the objective is to simultaneously estimate parameters for multiple related tasks to improve overall generalization, rather than focusing solely on a single target task. Multi-task learning has been extensively explored in various statistical and machine learning settings, including graphical models \citep{chen2010graph} and deep neural networks \citep{bingel2017identifying}.

Motivated by the predictive gains of transfer learning, several studies have explored model averaging approaches. \citet{zhang2019optimal} proposed a Mallows-type model averaging method for heteroscedastic partial linear models, using kernel smoothing for candidate estimation, and established asymptotic optimality together with a feasible covariance estimation procedure. \citet{2023Optimal} and \citet{ZHANG2023280} developed frequentist model averaging methods for transfer learning in semiparametric and quasi-likelihood models, respectively, using cross-validation (CV) to determine data-driven weights and proving asymptotic optimality and weight convergence. \citet{2024Prediction} studied model averaging with partially shared parameters across heterogeneous populations, obtaining optimal prediction weights under primary-model misspecification and asymptotically excluding misspecified auxiliary models under correct specification.

In this paper, our difficulty arises from the functional characteristics of the covariates. 
The covariance operator, the eigenfunctions and the effective truncation dimension may vary across domains. Hence, after Karhunen--Loève (KL) expansion, source and target models need not possess a common functional representation, and directly transporting the complete source-domain estimator is therefore inappropriate. We address this difficulty by constructing all source-assisted predictors in the partial-transfer framework: the parametric estimator \(\widehat{\beta}^{(m)}\) is transferred from the source domain \(m\), whereas the functional coefficients are kept target-specific. In this way, model averaging operates on the transferable finite-dimensional signal while insulating target prediction from potentially nontransferable functional heterogeneity. This structural distinction also leads to a theoretical problem different from the existing transfer-learning model averaging. 
The source-specific functional approximation affects the target prediction indirectly through the estimation of \(\beta^{(m)}\), whereas the target-domain truncation error enters every candidate predictor directly. Thus, estimation errors, functional truncation errors, and model-averaging uncertainty propagate asymmetrically across domains. Our theoretical analysis explicitly accommodates this interaction by allowing domain-specific truncation dimensions and deriving the validity of the cross-validation risk approximation and the resulting optimality properties under the functional transfer structure.

The rest of the paper is structured as follows: Section 2 introduces the model framework and parameter estimation; Section 3 proposes the optimal weight selection criterion; 
Section 4 elaborates on the theoretical properties of the method; 
Sections 5 and 6 report the simulation results and a real-data application, respectively, while Section 7 provides concluding remarks.
The detailed algorithm, explanatory notes on the regularity conditions, theoretical proofs, and additional simulation and real-data results are provided in the supplementary material.

\section{Model Framework and Parameter Estimation}

Assume that the target domain data $\{y_{i}^{(0)},z_{i}^{(0)},X_{ij}^{(0)}\}$, $i=1,\ldots,n_{0},j=1,\dots,v$ and $M$ source domain data $\{y_{i}^{(m)},z_{i}^{(m)},X_{ij}^{(m)}\}$, $m=1,\ldots,M$, $i=1,\ldots,n_{m},j=1,\dots,v$ follow the partial functional linear model below
\begin{equation}\label{eq:1}
	\begin{split}
		y_i^{(m)} &= \mu_i^{(m)} + \varepsilon_i^{(m)} 
		= z_i^{(m){T}} \beta^{(m)} 
		+ \sum_{j=1}^v \int_\mathcal{T} X_{ij}^{(m)}(t)\gamma_{j}^{(m)}(t)dt 
		+ \varepsilon_i^{(m)},\\
		&\qquad i=1,\ldots,n_{m},\ m=0,\ldots,M,
	\end{split}
\end{equation}
where $y_i^{(m)}$ is the scalar response variable; $\mu_i^{(m)}$ is the conditional expectation of $y_i^{(m)}$ that includes both the linear covariate part $z_i^{(m){T}} \beta^{(m)}$ and the functional covariate part $\sum_{j=1}^v \int_\mathcal{T} X_{ij}^{(m)}(t)\gamma_{j}^{(m)}(t)\,\mathrm{d}t$;  ${z}_i^{(m)}=(z_{i1}^{(m)},\ldots,z_{ip}^{(m)})^{T}$ is a $p$-dimensional random vector with mean zero and finite second moment, 
$\beta^{(m)}\in\mathbb{R}^{p}$ is an unknown $p$-dimensional parameter vector; 
the functional covariate $\{X_{ij}^{(m)}(t): t \in \mathcal{T}\} \in L^2(\mathcal{T})$ is a stochastic process in the space $L^2(\mathcal{T})$, satisfying $\mathbb{E}(X_{ij}^{(m)}(t)) = 0$ and $\mathbb{E}\|X_{ij}^{(m)}\|^2 = \mathbb{E}\langle X_{ij}^{(m)}, X_{ij}^{(m)} \rangle = \mathbb{E} \int_\mathcal{T} X_{ij}^{(m)2}(t) \mathrm{d}t < \infty$, 
with $L^2(\mathcal{T})$ denoting the set of all square-integrable functions defined on $\mathcal{T}$, and $\|\cdot\|$ and $\langle\cdot,\cdot\rangle$ representing the norm and inner product on $L^2(\mathcal{T})$, respectively, $\gamma_{j}^{(m)}(t)\in L^2(\mathcal{T})$ is the functional coefficient of $X_{ij}^{(m)}(t)$ satisfying $\|\gamma_{j}^{(m)}\|^2 < \infty$; and $\varepsilon_i^{(m)}$ is the random error term satisfying $\mathbb{E}(\varepsilon_{i}^{(m)}|{z}_{i}^{(m)},X_{i1}^{(m)},X_{i2}^{(m)},$
$\dots,X_{iv}^{(m)})=0$ and $\mathbb{E}\{(\varepsilon_{i}^{(m)})^{2}|{z}_{i}^{(m)},X_{i1}^{(m)},X_{i2}^{(m)},\ldots,X_{iv}^{(m)}\}=\sigma_{i,m}^{2}$. For simplicity, we set $\mathcal{T} = [0, 1]$. 
The partial functional linear model is a generalization of the classical linear regression model and the functional linear regression model, corresponding to the special cases $\gamma_{j}^{(m)}=0$ and $\beta^{(m)}=0$, respectively.

Denote the covariance function of the stochastic process $X_{j}^{(m)}(t)$ as \(K_{X_{j}^{(m)}}\). If \(K_{X_{j}^{(m)}}\) is continuous on \(\mathcal{T} \times \mathcal{T}\), Mercer's theorem (see, for example, \citealp{sang2025functional}) guarantees that
\begin{equation}\label{eq:2}
	\begin{aligned}
		K_{X_{j}^{(m)}}(s,t) &= \operatorname{cov}\left(X_{j}^{(m)}(s), X_{j}^{(m)}(t)\right) = \mathbb{E}\left(X_{j}^{(m)}(s) X_{j}^{(m)}(t)\right) \\
		&= \sum_{k=1}^{\infty} \lambda_{jk}^{(m)} \phi_{jk}^{(m)}(s) \phi_{jk}^{(m)}(t), \quad j = 1, 2, \dots, v, m = 0, \dots, M,
	\end{aligned}
\end{equation}
where \(\lambda^{(m)}_{j1}, \lambda^{(m)}_{j2}, \cdots\) are non-negative eigenvalues, and \(\phi^{(m)}_{j1}, \phi^{(m)}_{j2}, \cdots\) are a sequence of continuous and pairwise orthogonal eigenfunctions in the space $L^2(\mathcal{T})$. For convenience, we assume that the eigenvalues satisfy \(\lambda^{(m)}_{j1} > \lambda^{(m)}_{j2} > \cdots > 0\) in this paper, from which the KL representation can be derived
\begin{equation}\label{eq:3}
	X^{(m)}_{ij}(t) = \sum_{l=1}^{\infty} u^{(m)}_{ijl} \phi^{(m)}_{jl}(t),\quad i = 1, \dots, n_m, j = 1, \dots, v, m = 0, \dots, M,
\end{equation}
where \(u^{(m)}_{ijl} = \langle X^{(m)}_{ij}, \phi^{(m)}_{jl} \rangle\) are uncorrelated random variables with mean zero and variances $\mathbb{E}(u^{(m)2}_{ijl}) = \lambda^{(m)}_{jl}$. Meanwhile, we have \(\gamma^{(m)}_j(t) = \sum_{l=1}^{\infty} \gamma^{(m)}_{jl} \phi^{(m)}_{jl}(t)\) with \(\gamma^{(m)}_{jl} = \langle \gamma^{(m)}_j, \phi^{(m)}_{jl} \rangle\). Under the KL representation, the above model can be rewritten as
\begin{equation}\label{eq:4}
	y^{(m)}_i = z_i^{(m){T}} 
	\beta^{(m)} + \sum_{j=1}^v \sum_{l=1}^{\infty} u^{(m)}_{ijl} \gamma^{(m)}_{jl} + \varepsilon^{(m)}_i, \quad i = 1, \dots
	, n_m, m = 0, \dots, M.
\end{equation}
Then, we obtain 
\begin{align*}
	y^{(m)}_i 
	&= z_i^{(m)T} \beta^{(m)} + \sum_{j=1}^v \sum_{l=1}^{q^{(m)}_j} u^{(m)}_{ijl} \gamma^{(m)}_{jl} + \Gamma^{(m)}_i + \varepsilon^{(m)}_i \\
	&= z_i^{(m)T} \beta^{(m)} + \sum_{j=1}^v u_{ij}^{(m)T} \gamma^{(m)}_j + \Gamma^{(m)}_i + \varepsilon^{(m)}_i\\
	&= z_i^{(m)T} \beta^{(m)} + \sum_{j=1}^v u_{ij}^{(m)T} \gamma^{(m)}_j + \eta^{(m)}_i, \quad i = 1, \dots, n_m, \ m = 0, \dots, M,
\end{align*} 
where $u^{(m)}_{ij} = (u^{(m)}_{ij1}, u^{(m)}_{ij2}, \cdots, u^{(m)}_{ijq_j^{(m)}})^T$ and $\gamma^{(m)}_j = (\gamma^{(m)}_{j1}, \gamma^{(m)}_{j2}, \cdots, \gamma^{(m)}_{jq^{(m)}_j})^T$ with $q^{(m)}_j$ sufficiently large, $\Gamma^{(m)}_i = \sum_{j=1}^v \sum_{l=q_j+1}^{\infty} u^{(m)}_{ijl} \gamma^{(m)}_{jl}$ is the truncation error term, and $\eta^{(m)}_i=\Gamma^{(m)}_i + \varepsilon^{(m)}_i$ is the composite error term.

The corresponding matrix representation is
\begin{align*}
	Y^{(m)} &= \mu^{(m)} + \varepsilon^{(m)} \\
	&= {Z}^{(m)}{\beta}^{(m)} + \sum_{j=1}^{v} U_{q^{(m)}_j}^{(m)}\gamma_{j}^{(m)} + \Gamma^{(m)} + \varepsilon^{(m)} \\
	&= \left( {Z}^{(m)}, {U}^{(m)} \right) \begin{pmatrix} {\beta}^{(m)} \\ {\gamma}^{(m)} \end{pmatrix} + \Gamma^{(m)} + \varepsilon^{(m)} \\
	&= {H}^{(m)}{b}^{(m)} + \Gamma^{(m)} + \varepsilon^{(m)}\\
	&= {H}^{(m)}{b}^{(m)} + \eta^{(m)}, \quad m = 0, \dots, M,
\end{align*} 
where $Y^{(m)} = (y^{(m)}_1, y^{(m)}_2, \cdots, y^{(m)}_{n_m})^T$, 
$\mu^{(m)} = (\mu^{(m)}_1, \mu^{(m)}_2, \cdots, \mu^{(m)}_{n_m})^T$, 
$Z^{(m)} = (z^{(m)}_1, z^{(m)}_2,\allowbreak \cdots,\allowbreak z^{(m)}_{n_m})^T$ is an ${n_m} \times {p}$ matrix, 
$U^{(m)}_{q^{(m)}_j} =$ $(u^{(m)}_{1j}, u^{(m)}_{2j},\allowbreak \cdots,\allowbreak u^{(m)}_{n_mj})^T$ is an ${n_m} \times q^{(m)}_j$ matrix, $U^{(m)} = (U^{(m)}_{q^{(m)}_1}, U^{(m)}_{q^{(m)}_2}, \cdots, U^{(m)}_{q^{(m)}_v})$ is an ${n_m} \times q_m$ matrix with $q_m = \sum_{j=1}^v q^{(m)}_j$, 
$\gamma^{(m)} = (\gamma_1^{(m){T}}, \gamma_2^{(m){T}}, \cdots, \gamma_v^{(m){T}})^T$ is a $q_m \times 1$ vector, the extended covariate matrix $H^{(m)} = (Z^{(m)}, U^{(m)})$ is constructed as an $n_m \times p_m$ full column rank matrix with $p_m = {p} + q_m$, $b^{(m)} = (\beta^{(m){T}}, \gamma^{(m){T}})^T$ is a $p_m \times 1$ vector, $\Gamma^{(m)} = (\Gamma^{(m)}_1, \Gamma^{(m)}_2, \cdots, \Gamma^{(m)}_{n_m})^T = \mu^{(m)} - H^{(m)}b^{(m)}$, and $\varepsilon^{(m)} = (\varepsilon^{(m)}_1, \varepsilon^{(m)}_2, \cdots, \varepsilon^{(m)}_{n_m})^T$.

To estimate the above model, we employ least squares estimation to fit the coefficient $b^{(m)} = (\beta^{(m){T}}, \gamma^{(m){T}})^T$ for each domain
\begin{equation}\label{eq:5}
	\hat{b}^{(m)} = \operatorname*{arg\,min}_{b^{(m)} \in \mathbb{R}^{p_m}} \left\{  \|Y^{(m)} - H^{(m)} b^{(m)}\|^2  \right\},\quad m=0,\dots,M.
\end{equation}
The estimator of $b^{(m)}$ is obtained as $\hat{b}^{(m)} = (H^{(m)T} H^{(m)})^{-1}H^{(m)T} Y^{(m)}$, $m=0,\ldots,M$. Consequently, the candidate estimators of $\mu_i^{(0)}$ corresponding to the target model ($m=0$) and the $M$ source models ($m=1,\ldots,M$) are defined as
\begin{equation}\label{eq:6}
	\hat{\mu}_{i,m}^{(0)}=z_i^{(0)T} \hat\beta^{(m)} + \sum_{j=1}^v u_{ij}^{(0)T} \hat\gamma^{(0)}_j, \quad i = 1,  \dots, n_0,  m=0,\ldots,M,
\end{equation}
respectively, 
where $z_i^{(0)}$ and $u_{ij}^{(0)}$ denote the covariate vectors for the $i$-th observation in the target domain, 
$\hat{\beta}^{(m)}$ is the parametric coefficient vector estimated from the $m$-th model, and $\hat{\gamma}_j^{(0)}$ denotes the coefficient for the functional component estimated exclusively from the target model data. The construction in \eqref{eq:6} is central to our transfer mechanism. Rather than transporting a complete source-domain model, we transfer only \(\widehat{\beta}^{(m)}\) and reconstruct each candidate predictor using the target-domain scores \(u_{ij}^{(0)}\) and functional coefficient \(\widehat\gamma_j^{(0)}\). This is important because functional predictors may have domain-specific covariance operators, eigenfunctions, and truncation dimensions, so their coefficient vectors need not share a common coordinate representation. Thus, \eqref{eq:6} exploits transferable finite-dimensional information without requiring alignment of the functional structures across domains.

\section{Weight Selection Criterion and Model Averaging Prediction}

Under the transfer learning framework, our goal is to improve the prediction accuracy on the target domain data by transferring the shared knowledge from the source models. In the weight space $\mathcal{\mathcal{\mathcal{\mathcal{\mathcal{\mathcal{W}}}}}} = \{{w} \in [0,1]^{M+1}: \sum_{m=0}^{M} w_m = 1\}$, the $(M+1)$-dimensional probability simplex, we define the weight vector as ${w} = (w_0, w_1, \ldots, w_M)^T$. 
Then, the final predictor of $\mu_i$ is $\hat{\mu}_i^{(0)}({w}) = \sum_{m=0}^{M} w_m \hat{\mu}^{(0)}_{i,m}$. To select appropriate weights, we adopt the $K$-fold CV to construct the weight selection criterion. 
Specifically, we randomly partition the target domain data $\{y_{i}^{(0)},z_{i}^{(0)},X_{ij}^{(0)}\},i=1,\dots,n_0,j=1,\dots,v$ into $K$ mutually exclusive subsets $\mathcal{G}_1, \ldots, \mathcal{G}_K$, where $2 \leq K \leq n_{0}$. 
Each subset has equal size $n_0/K$. 
Without loss of generality, we assume that $n_0/K$ is a positive integer. 
For each fold $k=1,\ldots, K$, let $\mathcal{G}^c_k = \{1,\ldots,n_0\} \setminus \mathcal{G}_k$ denote the index set obtained by removing the indices belonging to $\mathcal{G}_k$. 
For the $M$ source models, we estimate $b^{(m)}$ using all data from the $m$-th source, respectively; for the target model $(m=0)$, we estimate ${b}^{(0)}$ using observations in $\mathcal{G}_{k}^{c}$. 
For each test observation $i \in \mathcal{G}_{k}$, we compute the predicted value $\hat{\mu}_{i,m,[\mathcal{G}_{k}^{c}]}^{(0)}$ of $y_{i}^{(0)}$ in each model, and further construct the weighted predictor
$\hat{\mu}_{i,[\mathcal{G}_{k}^{c}]}^{(0)}({w}) = \sum_{m=0}^{M} w_{m} \hat{\mu}_{i,m,[\mathcal{G}_{k}^{c}]}^{(0)}$. 
Accordingly, the weight selection criterion based on the $K$-fold CV is defined as
\begin{equation}\label{eq:7}  
	CV({w}) = \frac{1}{n_0} \sum_{k=1}^{K} \sum_{i \in \mathcal{G}_k} \left\{ y^{(0)}_i - \hat{\mu}^{(0)}_{i,[\mathcal{G}^c_k]}({w}) \right\}^2.
\end{equation}

Therefore, the optimal weight vector can be obtained by solving the following constrained optimization problem:
\begin{equation}\label{eq:8}  
	\hat{{w}} = \arg\min_{{w} \in \mathcal{\mathcal{\mathcal{\mathcal{\mathcal{\mathcal{W}}}}}}} CV({w}). 
\end{equation}

Finally, given a new observation $\{z_{n_{0}+1}^{(0)},X_{n_{0}+1,j}^{(0)}\}, j=1,\ldots,v$ from the target domain, the model averaging prediction of $y^{(0)}_{n_{0}+1}$ is $\hat{\mu}^{(0)}_{n_{0}+1}(\hat{{w}})$.

We summarize the above procedure in Algorithm~S1 in Section S1 of the supplementary material, referred to as Transfer Learning for Partial Functional Linear Model Averaging (TL-PFLMA).

\section{Theoretical Properties}

The theoretical properties of the proposed method are established in this section. 
We first establish that the expected CV criterion is asymptotically equivalent to the expected out‑of‑sample prediction risk
\(PR({w}) = \mathbb{E}[\{ y_{n_0+1}^{(0)} - \hat{\mu}_{n_0+1}^{(0)}({w}) \}^2 \,|\, \mathcal{D}_0,\mathcal{D}_1,\ldots,\mathcal{D}_M]\), as stated in Theorem~\ref{prop:unbias}. Here, $\mathcal{D}_0$ denotes the target data set and $\mathcal{D}_1,\dots,\mathcal{D}_M$ denote the source data sets; 
these notations are defined in Algorithm~S1 in Section~S1 of the supplementary material. 
Since $PR(w)$ depends on the unknown population distribution and is thus infeasible to compute directly, this asymptotic equivalence provides a theoretical justification for adopting the CV criterion as our weight‑selection rule.
We next derive the asymptotic optimality of the proposed model‑averaging predictor under target‑model misspecification in Theorem~\ref{thm:opt}, and establish consistency for the estimated weight vector when the target model is correctly specified in Theorem~\ref{thm2}.
It is worth noting that, within our theoretical framework, a correctly specified target model requires that all true covariates of the target model be included in the model fitting procedure.

For convenience, we define several notations before presenting the formal theoretical properties. For $m=0,\dots,M$, let \(\hat{b}_m^{(0)} = (\hat{\beta}^{(m)T}, \hat{\gamma}^{(0)T})^T\), where the first component $\hat{\beta}^{(m)}$ is the estimator of ${\beta}^{(m)}$ from the $m$-th model, and the second component $\hat{\gamma}^{(0)}$ is the estimator of ${\gamma}^{(0)}$ in the target domain. For $k=1,\dots,K$ and $i\in\mathcal{G}_k$, denote 
\begin{equation*}
	\hat{b}_{m,[\mathcal{G}_k^{c}]}^{(0)} = \begin{cases}
		\{(\hat{\beta}_{[\mathcal{G}_k^c]}^{(0)})^T, (\hat{\gamma}_{[\mathcal{G}_k^{c}]}^{(0)})^T\}^T, & \text{if } m = 0, \\
		\{(\hat{\beta}^{(m)})^T, (\hat{\gamma}_{[\mathcal{G}_k^{c}]}^{(0)})^T\}^T, & \text{if } m = 1,\dots,M,
	\end{cases}
\end{equation*}
where for $m=0$, the first component $\hat{\beta}_{[\mathcal{G}_k^c]}^{(0)}$ is the target-specific linear parameter estimator obtained using the out-of-fold samples in $\mathcal{G}_k^c$; for $m=1,\dots,M$, the first component $\hat{\beta}^{(m)}$ is obtained from the $m$-th source model; and the second component $\hat{\gamma}_{[\mathcal{G}_k^{c}]}^{(0)}$ is the functional parameter estimator obtained using the out-of-fold samples in $\mathcal{G}_k^{c}$. The corresponding in-sample prediction of the $m$-th model is denoted by $\hat{\mu}_{i,m,[\mathcal{G}_k^c]}^{(0)}$. Then the weighted averaging estimator can be written as $\hat{\mu}_{i,[\mathcal{G}_k^c]}^{(0)}(w)=\sum_{m=0}^{M}w_m\hat{\mu}_{i,m,[\mathcal{G}_k^c]}^{(0)}$. 
The pseudo-true value of $b^{(m)}$ is formally defined
as the minimizer of the population squared-error risk within each domain, representing the theoretical limit of the sample estimator $\hat{b}^{(m)}$ as the sample size tends to  infinity. Specifically,
\begin{equation}\label{eq:pseudo}
	\tilde{b}^{(m)} = \arg\min_{b^{(m)} \in \mathbb{R}^{p_m}} \mathbb{E}\left[ \|Y^{(m)} - H^{(m)}b^{(m)}\|^2 \right],
	\quad m = 0, \ldots, M,
\end{equation}
where we assume this minimizer exists for every model. For its counterpart in transfer learning, we denote
$\tilde{b}_m^{(0)} = \{(\tilde{\beta}^{(m)})^T, (\tilde{\gamma}^{(0)})^T\}^T$, where the first component $\tilde{\beta}^{(m)}$ is the pseudo-true value of the linear parameter in the $m$-th model, and the second component $\tilde{\gamma}^{(0)}$ is the pseudo-true value of the functional parameter in the target domain. 
Note that both $\hat{b}_{m,[\mathcal{G}^c_k]}^{(0)}$ and $\hat{b}_m^{(0)}$ converge to the same limiting value $\tilde{b}_m^{(0)}$ as the sample size grows large. 
The prediction of the $m$-th model based on the pseudo-true value is defined as $\tilde{\mu}_{i,m}^{(0)}=z_i^{(0)T}\tilde\beta^{(m)} + \sum_{j=1}^v u_{ij}^{(0)T} \tilde\gamma^{(0)}_j, m=0, \ldots, M$, and the corresponding averaging prediction is $\tilde{\mu}_{i}^{(0)}({w}) = \sum_{m=0}^{M} w_{m} \tilde{\mu}_{i,m}^{(0)}$. Further, we introduce the notations associated with the new observation. Define the prediction of $y_{n_0+1}^{(0)}$  under the $m$-th model based on $\tilde{b}_m^{(0)}$ as $\tilde{\mu}_{n_0+1,m}^{(0)}=z_{n_0+1}^{(0)T}
\tilde\beta^{(m)} + \sum_{j=1}^v u_{n_0+1,j}^{(0)T} \tilde\gamma^{(0)}_j$ and the corresponding averaging prediction as $\tilde{\mu}_{n_0+1}^{(0)}({w}) = \sum_{m=0}^{M} w_{m} \tilde{\mu}_{n_0+1,m}^{(0)}$.
Finally, define the risk function as
\( R(w) = \mathbb{E}[\{ \mu_{n_0+1}^{(0)} - \hat{\mu}_{n_0+1}^{(0)}(w) \}^2 \,|\, \mathcal{D}_0,\mathcal{D}_1,\ldots,\mathcal{D}_M] \), and the risk function associated with the pseudo-true values as
\( \tilde{R}(w) = \mathbb{E}[\{ \mu_{n_0+1}^{(0)} - \tilde{\mu}_{n_0+1}^{(0)}(w) \}^2]\). We further define minimal pseudo-true risk in the weight space $\mathcal{W}$ as $\xi_n=\inf_{w\in\mathcal W}\tilde R(w).$
Let $\mathcal{O}(\tilde{b}_m^{(0)}, c)$ be a neighborhood of $\tilde{b}_m^{(0)}$ for a positive constant $c$, satisfying $\|\tilde{b}_m^{(0)} - b\| \leq c$ for any $b \in \mathcal{O}(\tilde{b}_m^{(0)}, c)$. To establish the asymptotic optimality of the proposed method, we first list some regularity conditions.

\textbf{Condition 1)} The covariance function of the functional covariate \(X_j^{(m)}(t)\) is continuous, and its eigenvalues \(\lambda_{jl}^{(m)}\) satisfy: there exist two constants \(C \) and \(a > 1\) such that for all \(l \geq 1\), \(C^{-1} l^{-a} \leq \lambda_{jl}^{(m)} \leq C l^{-a}\), \(j=1,\dots,v\), \(m=0,\dots,M\). For convenience, here and elsewhere, \(C\) may change from line to line. The KL coefficients \(\gamma_{jl}^{(m)} = \langle \gamma_j^{(m)}, \phi_{jl}^{(m)} \rangle\) of the regression coefficient function \(\gamma_j^{(m)}(t)\) satisfy: there exist two constants \(C\) and \(b > a/2 + 1\) such that \(|\gamma_{jl}^{(m)}| \leq C l^{-b}\), \(j=1,\dots,v\), \(m=0,\dots,M\). For the truncation number \(q_j^{(m)}\) in the KL expansion, we assume that for each \(m = 0, \dots, M\) and \(j = 1, \dots, v\), \(q_j^{(m)} \sim n_m^{1/(a+2b)}\), where the notation \(a_n \sim b_n\) means that there exist constants \(0 < c_1 < c_2 < \infty\) such that \(c_1 \leq a_n / b_n \leq c_2\) for all sufficiently large \(n\). Furthermore, the total dimension of the parameters in the \(m\)-th model, denoted by \(p_m = p + \sum_{j=1}^v q_j^{(m)}\), satisfies \(p_m = o(n_m^{1/2})\).

\textbf{Condition 2)} For each \( m = 0, \dots, M \) and \( j=1,\dots,v \), the error term \(\varepsilon_i^{(m)}\) is independent of \((z_i^{(m)}, X_{ij}^{(m)})\) for all observations \(i\).

\textbf{Condition 3)} For each \(m = 0, \dots, M\), \(\|\hat{b}^{(m)} - \tilde{b}^{(m)}\| =\allowbreak O_p ( p_m^{1/2} n_m^{-1/2}  M^{1/2})\), where \(\tilde{b}^{(m)}\) is the pseudo-true value defined in \eqref{eq:pseudo}.

\textbf{Condition 4)} \(\mathbb{E}[(\mu_i^{(0)})^4] < \infty\), \(\mathbb{E}[(\tilde{\mu}_{i,m}^{(0)})^4] < \infty\), \(\mathbb{E}[(\varepsilon_i^{(0)})^4] < \infty\), \(m = 0, \ldots, M\), \(i=1,\ldots,n_0\).

\textbf{Condition 5)} The prediction \(\hat{\mu}_{i,m,[\mathcal{G}_k^{c}]}^{(0)}\) is differentiable with respect to \(\hat{b}_{m,[\mathcal{G}_k^{c}]}^{(0)}\), and there exists a constant \(c > 0\) such that \(\mathbb{E} \left[ \sup\limits_{\bar{b} \in \mathcal{O}(\tilde{b}_{m}^{(0)}, c)} \left\| \frac{\partial \hat{\mu}_{i,m,[\mathcal{G}_k^{c}]}^{(0)}}{\partial \hat{b}_{m,[\mathcal{G}_k^{c}]}^{(0)}} \right\| \bigg|_{\hat{b}_{m,[\mathcal{G}_k^{c}]}^{(0)}=\bar{b}} \right]^2 = O(p_m)\).

\textbf{Condition 6)} \(\xi_n^{-1} \sup_{w \in \mathcal{W}}| \{\mu_{n_0+1}^{(0)} - \hat{\mu}_{n_0+1}^{(0)}(w)\}^2 - \{\mu_{n_0+1}^{(0)} - \tilde{\mu}_{n_0+1}^{(0)}(w)\}^2|\) is conditionally uniformly integrable given \(\mathcal D_0,\dots,\mathcal D_M\).

\textbf{Condition 7)} \((\bar{p} \underline{n}^{-1/2}  M^{1/2} \lor \bar{p}^2 \underline{n}^{-1}  M ) \xi_n^{-1} = o(1)\), where \(\bar{p} = \max_{0 \leq m \leq M}{p_m}\) and \(\underline{n} = \min_{0 \leq m \leq M} {n_m}\).

Detailed discussion of Conditions 1)--7) is provided in Subsection~S2.1 of the supplementary material.

\begin{theorem}
	\label{prop:unbias}
	If Conditions 1)--4) hold, then for any weight vector
	$w \in \mathcal{W}$, the expected CV loss is asymptotically
	equivalent to the expectation of the out-of-sample prediction risk. That is,
	\[
	\mathbb{E}[CV(w)] = \mathbb{E}[PR(w)] + o(1),
	\]
	where $\mathbb{E}[PR(w)]$ is the leading term and $o(1)$ is an asymptotically negligible remainder.
\end{theorem}
The proof is deferred to Subsection~S3.1 of the supplementary material. Our target is to minimize the out‑of‑sample prediction risk $PR(w)$, which is practically infeasible due to its dependence on the unknown target‑domain data‑generating distribution. The cross‑validation loss $CV(w)$, by contrast, can be fully computed from the observed data. 
Theorem~\ref{prop:unbias} guarantees that $CV(w)$ yields an asymptotically valid approximation for the expected out‑of‑sample risk, justifying its use as our feasible weight‑selection criterion. Further, using the decomposition
$\mathbb{E}[PR(w)] = \mathbb{E}[\{y_{n_0+1}^{(0)} - \mu_{n_0+1}^{(0)}\}^2] + \mathbb{E}[R(w)] + o(1)$, 
where the first term does not depend on $w$, we see that the CV‑based weight selection criterion asymptotically aims at minimizing $R(w)$ in expectation. This fact underpins the asymptotic optimality result presented in Theorem~\ref{thm:opt} below.

\begin{theorem}\label{thm:opt}
	If Conditions 1) -- 7) hold, then $R(\hat{w}) / \inf_{w\in\mathcal{W}} R(w) \stackrel{p}{\to} 1$, where \(\stackrel{p}{\to}\) denotes convergence in probability.
\end{theorem}

The proof is provided in Subsection~S3.2 of the supplementary material.
Theorem~\ref{thm:opt} establishes the asymptotic optimality of the proposed method, showing that its out-of-sample risk asymptotically achieves the theoretical lower bound. Asymptotic optimality is a standard theoretical property for model averaging estimators, which has been extensively investigated by many researchers, like \citet{hansen2007least}, \citet{wan2010least}, and \citet{zhang2013model}. 

Next, we consider the convergence of the weight estimators when the target model is correctly specified. Define a model as an informative model if it shares the same pseudo-true value $\tilde{\beta}^{(0)}$ as the target model, and let $\mathcal{I} \subseteq \{0,1,\dots,M\}$ denote its corresponding index set (clearly, $0 \in \mathcal{I}$). Let $\mathcal{I}^c$ be the complement of $\mathcal{I}$, $\hat{\tau} = \sum_{m \in \mathcal{I}} \hat{w}_m$, and $\overline{\mathcal{W}} = \{ w \in \mathcal{W}: \sum_{m \in \mathcal{I}} w_m = 0 \}$ be a subset of $\mathcal{W}$. 
Any weight vector in $\overline{\mathcal{W}}$ assigns zero weight to all models indexed by $\mathcal{I}$, so that all weight mass is allocated to models indexed by $\mathcal{I}^c$.

\textbf{Condition 8)} $\left\| \tilde{\gamma}^{(0)} - \gamma^{(0)} \right\|^2 = O_p\left( n_0^{-\frac{2b-1}{a+2b}} \right)$, where $\gamma^{(0)} = \big( (\gamma_1^{(0)})^T, (\gamma_2^{(0)})^T, \dots, (\gamma_v^{(0)})^T \big)^T$, and $\tilde{\gamma}^{(0)} = \big( (\tilde{\gamma}_1^{(0)})^T, (\tilde{\gamma}_2^{(0)})^T, \dots, (\tilde{\gamma}_v^{(0)})^T \big)^T$. And $n_0^{-\frac{2b-1}{2(a+2b)}} \cdot \big(\bar{p}n^{-1/2}M^{1/2} \wedge \bar{p}^2n^{-1}M\big)^{-1} = o(1)$, where the constants $a$ and $b$ are given in Condition 1).

\textbf{Condition 9)} For any $m \in \mathcal{I}^c$, $\mathbb{E}( \mu_{n_0+1}^{(0)} - \tilde{\mu}_{n_0+1,m}^{(0)} ) = O(1)$.

\textbf{Condition 10)} $\left\{ \left( \bar{p}{\underline{n}}^{-1/2} M^{1/2} \right) \vee \left( \bar{p}^2 \underline{n}^{-1} M \right) \right\} \left\{ \inf_{w\in\overline{\mathcal{W}}} \tilde{R}(w) \right\}^{-1} = o(1)$.

Detailed discussion of Conditions 8)--10) is provided in Subsection~S2.2 of the supplementary material.
We summarize the convergence property of the weight estimators in Theorem~\ref{thm2} below, with the detailed proof deferred to Subsection~S3.3 of the supplementary material.

\begin{theorem}\label{thm2}
	If Conditions 1) -- 5) and 8) -- 10) hold, then $\hat{\tau} \stackrel{p}{\to} 1$.
\end{theorem}

Theorem~\ref{thm2} shows that when the target model is correctly specified, the proposed model averaging method can asymptotically concentrate all weights on informative models, which means that it can automatically identify source models that are beneficial to the target task while selectively ignoring misleading models. 
From the definition of informative models, it can be seen that even if a source model is misspecified, it can still contribute positively to the prediction of the target model as long as its parametric information shares similarities with the target task. Furthermore, if multiple source models differ significantly from the target task, these models will be assigned asymptotically small weights or even zero weights to ensure the robustness of the proposed method.

In applications involving large collections of data sets, a conventional procedure generates predictions separately on each data set followed by simple averaging of these outputs, as illustrated by \citet{battey2018distributed}. This approach introduces a critical drawback: misspecified models, compounded by complex data structures, can lead to dramatic inflation of prediction errors under simple averaging. Theorem~\ref{thm2} accordingly guarantees that our procedure yields smaller prediction errors and superior predictive performance relative to simple averaging.

\section{Simulation Studies}
\label{sec:numerical_experiments}

To evaluate the finite-sample performance of TL-PFLMA, we conduct simulation experiments under various parameter configurations and compare it with some competing methods.

\subsection{Data Generation Process}
\label{subsec:data_generation}

Consider the model 
\[
\begin{aligned}
	y_i^{(m)} &= \mu_i^{(m)} + \varepsilon_i^{(m)} = z_i^{(m){T}} \beta^{(m)} + \int_0^1 X_{i}^{(m)}(t)\gamma^{(m)}(t)dt + \varepsilon_i^{(m)}, \\
	&\qquad i=1,\ldots,n_m,\ m=0,\ldots,M,
\end{aligned}
\]
comprising one target domain ($m=0$) and $M$ source domains ($m=1,\ldots,M$). The dimension of linear covariates is $p=6$, ${z}_i^{(m)} \sim N(0, {\Sigma}_{6})$, ${\Sigma}_{6}=(\sigma_{jg})$, where $\sigma_{jg} = (0.5)^{|j-g|}, j,g=1,\ldots,6$. The domain of the functional covariate is $\mathcal{T}=[0,1]$, observed at 100 equally spaced grid points $t_k=0.01k$ for $k=1,2,\dots,100$. 
The functional covariate $X_i^{(m)}(t) = \sum_{l=1}^5 u_{il}^{(m)} \phi_l(t)$ is generated using the Karhunen-Loève expansion with the truncation number 5, where $u_{il}^{(m)} \sim N(0, \lambda_l)$. The eigenvalues are given by ${1}/{l^{3}}$, the eigenfunctions are $\phi_l(t) = \sqrt{2} \sin(l\pi t)$, and the coefficient function is $\gamma^{(m)}(t)=\sum_{l=1}^5\gamma_l^{(m)}\phi_l(t)$. The random error term is generated as \(\varepsilon^{(m)}_i \sim N(0, \eta^2)\). To control the signal-to-noise ratio, we consider \(R^2 \in \{0.1, 0.2, \ldots, 0.9\}\). Accordingly, the noise standard deviation \(\eta\) is determined by the relationship \(R^{2} = \sigma_{\mu}^{2} / (\sigma_{\mu}^{2} + \eta^{2})\), where \(\sigma_{\mu}^{2}\) denotes the variance of the true signal component \(\mu_i^{(m)}\).

Four simulation settings are considered, covering two values for the number of source domains (\(M=\) 3 and 6) and two target‑model scenarios (correctly specified and misspecified).
Settings 1 and 2 use $M=3$, whereas Settings 3 and 4 use $M=6$, with the first setting in each pair correctly specified and the second misspecified.
Detailed coefficient configurations and sample-size settings are provided in Subsection~S4.1 of the supplementary material. All simulations are repeated 500 times with varying sample sizes and \(R^2\).
To evaluate the finite-sample performance of the proposed TL-PFLMA method,
we compare it with nine competing methods: Trans-Lasso \citep{2022Transfer},
Trans-GLM \citep{2023Transfer}, Trans-SimpMA, Trans-SAIC, Trans-SBIC
\citep{buckland1997model}, Trans-AIC \citep{akaike1973information},
Trans-BIC \citep{schwarz1978estimating}, LSE-Tar, and LSE-All.
Detailed descriptions of these methods are provided in Subsection~S4.1 of the supplementary material.
Moreover, we generate a new set of observations on the target domain and calculate the mean squared error (MSE) as the evaluation metric:
$\text{MSE} = \frac{1}{n^{*}} \sum_{i=1}^{n^{*}} \left( \mu_i^{(0)} - \hat{\mu}_i^{(0)} \right)^2$,
where $n^{*}=500$ is the sample size of the new test data. 

\subsection{Results}

We perform supplementary simulations to explore how different CV‑fold configurations influence performance. 
As shown in Figure~S2 of Subsection~S4.3 of the supplementary material, we observe that the choice of CV fold has little impact on the numerical outcomes. 
Accordingly, we adopt 5‑fold CV for all analyses throughout this paper.

\begin{figure}[!htbp]
	\centering
	\includegraphics[width=\linewidth]{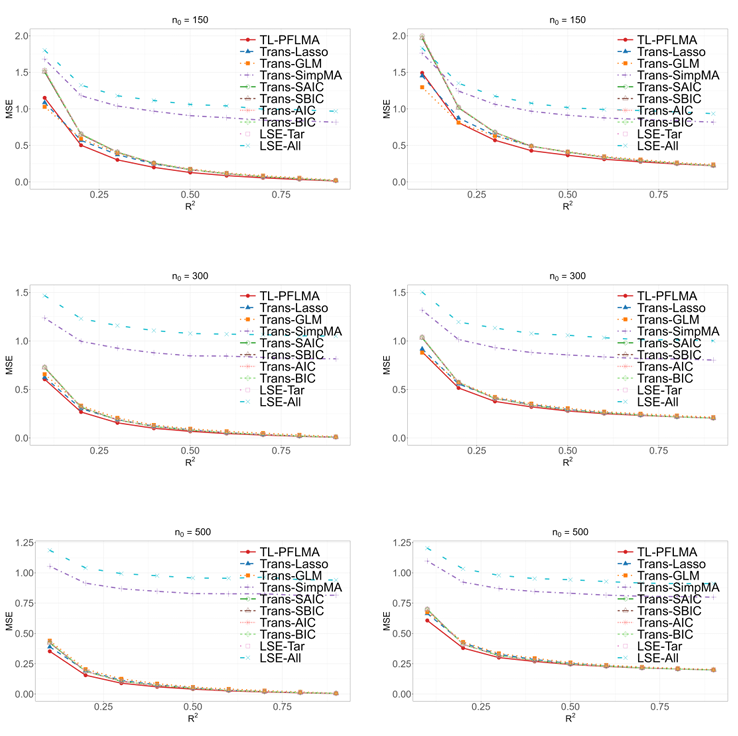}	
	\centering
	\caption{Average MSE of all methods as $R^2$ varies. The three rows correspond to the target sample sizes $n_0 = 150$, $300$, and $500$ (from top to bottom), and the two columns correspond to Setting 1 (left) and Setting 2
		(right), respectively.
	}
	\label{fig:summary}
\end{figure}

The averaged‑MSE simulation results based on 500 replications for Settings 1 and 2 are presented in \Cref{fig:summary}, while the corresponding results for Settings~3 and~4 are deferred to
Figure~S1 in Subsection~S4.2 of the supplementary material.
Overall, the MSE decreases as either $R^2$ or the target-domain sample size increases.
TL-PFLMA achieves the lowest or nearly lowest MSE in most settings, with a more pronounced advantage when the signal-to-noise ratio is low, where borrowing information from source domains is particularly beneficial.
Trans-Lasso and Trans-GLM exhibit similar gains from transfer learning and slightly outperform TL-PFLMA only in the most challenging case with $R^2=0.1$ and $n_0=150$; this difference disappears as $R^2$ increases.
Under model misspecification, TL-PFLMA effectively exploits the information from the source domain, consistent with the asymptotic optimality result established in Theorem~\ref{thm:opt}. 
The complete numerical results for all four simulation settings are reported in Subsection~S4.2 of the supplementary material.

\Cref{fig:tl_pflma_weight_analysis}(a) presents the average weight distribution of the proposed TL-PFLMA method in Settings 1 and 3. As shown in the stacked area plot, the weights concentrate on informative domains for all $R^2$ levels and sample sizes. Notably, informative source models are assigned even higher weights than the target model, which may be explained by their larger sample sizes. 
In other words, models with minor differences in parameter effects tend to receive larger weights, and this pattern becomes more pronounced as $R^2$ increases.  
To eliminate the confounding effects, we further consider Settings 1 and 3 with equal sample sizes across all domains, taking values in $\{150, 300, 500, 1000\}$.
\Cref{fig:tl_pflma_weight_analysis}(b) displays the total weight assigned to the informative models for $M=3$ (left panel) and $M=6$ (right panel).
Across all scenarios, the total weight allocated to informative models increases to one as $n_0$ grows, in agreement with Theorem ~\ref{thm2}.
For a fixed sample size, this convergence is generally stronger in larger $R^2$, with similar patterns for $M=3$ and $M=6$.

\begin{figure}[!htbp]
	\centering
\includegraphics[width=\linewidth]{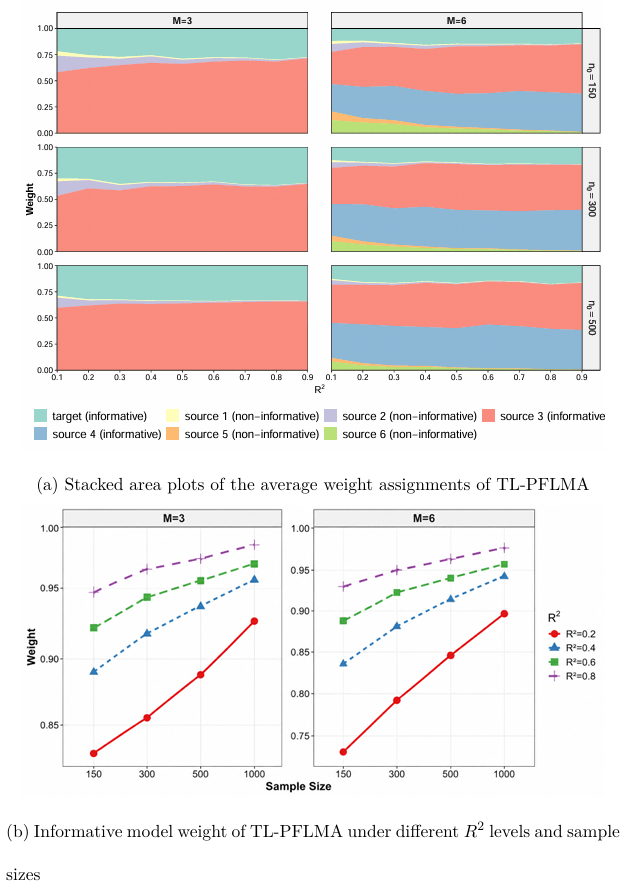}	
	\caption{Average weight assignments of the proposed TL-PFLMA under correctly specified target model in Settings 1 (left) and 3 (right).}
	\label{fig:tl_pflma_weight_analysis}
\end{figure}

\section{Real Data Analysis}
\label{sec:case-study}

\begin{figure}[htbp]
	\centering
	\includegraphics[width=0.7\textwidth]{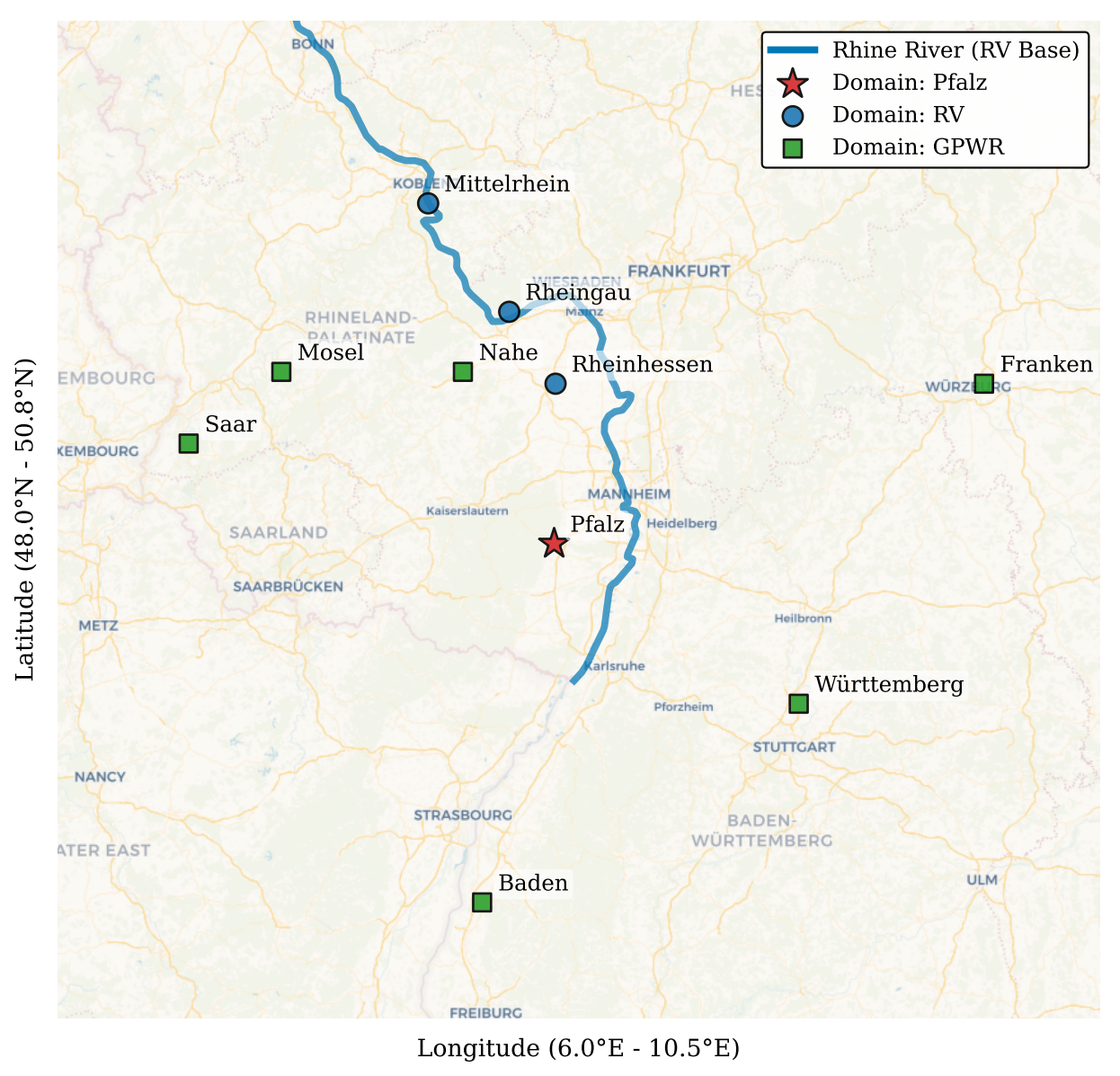}
	\caption{Geographical distribution and domain partition of the German wine-producing regions.}
	\label{fig:wine_regions}
\end{figure}

We now evaluate the practical performance of the proposed method using a real-world wine data set. The wine data set is available for download from \url{https://ucphchemometrics.com/}. The data set contains a total of 90 observational records of wines, each characterized by three types of information: basic information such as sample ID, origin and rating, Fourier transform infrared spectroscopy detection data of 24 volatile organic compounds, and chromatogram data of 145 compounds. All samples are from 10 German wine-producing regions. Based on geographical location, the wine-producing regions are grouped into three domains: Pfalz, Rhine Valley (RV), and German Peripheral Wine Region (GPWR). After excluding observations with missing ratings, the corresponding sample sizes are 38, 11, and 14. 
Figure~\ref{fig:wine_regions} illustrates the geographical distribution of the three domains. Pfalz is treated as a separate domain, while RV consists of Rheinhessen, Mittelrhein, and Rheingau, which are geographically clustered along the Rhine River. GPWR comprises Mosel, Saar, Baden, Franken, W{\"u}rttemberg, and Nahe, which are more geographically dispersed. This partition provides three distinct regional groups for evaluating cross-domain knowledge transfer under different degrees of geographical heterogeneity.

Each domain is treated in turn as the target, with the other two serving as sources. Correlation screening followed by VIF filtering (\(\mathrm{VIF}>5\)) retains volatile acidity and sorbic acid as the significant scalar predictors. Our main objective is to predict the Vivino ratings based on the chromatographic data, as well as volatile acidity and sorbic acid content. Denote $Y^{(m)}$ as the Vivino score, $z_1^{(m)}$ as volatile acidity, $z_2^{(m)}$ as sorbic acid content, $t$ as retention time, and $X(t)$ as the relative peak area of the chromatogram. To compare the out-of-sample prediction risk, we randomly split the target domain data into training and test samples in a 7:3 ratio. The mean squared prediction error (MSPE) is calculated as
$\text{MSPE} = \frac{1}{n_{\text{test}}} \sum_{i=1}^{n_{\text{test}}} \left( y_{\text{test},i} - \hat{y}_{\text{test},i} \right)^2$,
where $n_{\text{test}}$ is the number of samples in the target domain test set, $y_{\text{test},i}$ is the true value of the $i$-th test sample, and $\hat{y}_{\text{test},i}$ is the predicted value of the $i$-th test sample. Predicted Vivino ratings are truncated to the admissible range \([1,5]\) for all methods.
The procedure is repeated 500 times, and performance is evaluated using the mean, standard error, and winning rate of the test MSPE.
The winning rate refers to the empirical frequency (in percentage), across the 500 replications, at which the corresponding method yields the minimum MSPE.

\begin{table}[!htbp]
	\centering
	\caption{The mean, standard error (SE) and winning rate of MSPE for different methods across the three wine regions. Bold numbers correspond to the best-performing method in each column. 
	}
	\label{tab:mspe_wine}
	\small 
	\begin{threeparttable}
		\resizebox{\textwidth}{!}{
			\begin{tabular}{lccccccccc}
				\toprule
				\multirow{2}{*}{\textbf{Method}} & \multicolumn{3}{c}{\textbf{Pfalz}} & \multicolumn{3}{c}{\textbf{RV}} & \multicolumn{3}{c}{\textbf{GPWR}} \\
				\cmidrule(lr){2-4} \cmidrule(lr){5-7} \cmidrule(lr){8-10}
				& Mean & SE & Win Rate & Mean & SE & Win Rate & Mean & SE & Win Rate \\
				\midrule
				TL-PFLMA & 0.0305 & 0.0108 & \textbf{47.8\%} & \textbf{0.0361} & \textbf{0.0266} & \textbf{53.6\%} & \textbf{0.0513} & 0.0850 & \textbf{45\%} \\
				Trans-Lasso & \textbf{0.0297} & \textbf{0.0086} & 33.4\% & 0.0623 & 0.0717 & 11.8\% & 0.0666 & 0.0767 & 35.2\% \\
				Trans-GLM & 0.0313 & 0.0094 & 17\% & 0.0590 & 0.0663 & 31.4\% & 0.0601 & \textbf{0.0466} & 16.8\% \\
				Trans-SimpMA & 1.8555 & 0.1375 & 0\% & 1.9226 & 0.4754 & 0\% & 1.4876 & 0.2962 & 0\% \\
				Trans-SAIC & 0.0551 & 0.0218 & 0.2\% & 0.1296 & 0.1224 & 1.2\% & 0.1178 & 0.0793 & 0.6\% \\
				Trans-SBIC & 0.0551 & 0.0218 & 0\% & 0.1296 & 0.1224 & 0\% & 0.1178 & 0.0793 & 0.2\% \\
				Trans-AIC & 0.0561 & 0.0233 & 1.6\% & 0.1340 & 0.1339 & 2\% & 0.1196 & 0.0878 & 2.2\% \\
				Trans-BIC & 0.0561 & 0.0233 & 0\% & 0.1340 & 0.1339 & 0\% & 0.1196 & 0.0878 & 0\% \\
				LSE-Tar & 8.2720 & 0.2477 & 0\% & 8.2838 & 0.3954 & 0\% & 7.6124 & 0.3721 & 0\% \\
				LSE-All & 8.2720 & 0.2477 & 0\% & 8.2838 & 0.3954 & 0\% & 7.6124 & 0.3721 & 0\% \\
				\bottomrule
			\end{tabular}
		}
	\end{threeparttable}
\end{table}

According to \Cref{tab:mspe_wine}, TL-PFLMA attains the highest winning rate across three target regions. It also yields the smallest mean MSPE for RV and GPWR. 
For Pfalz, Trans-Lasso has a slightly smaller mean MSPE, whereas TL-PFLMA achieves a higher winning rate, indicating greater stability across repeated splits. 
Trans-Lasso and Trans-GLM provide competitive performance in certain scenarios but do not achieve the overall stability. In contrast, Trans-SimpMA exhibits substantially larger MSPE values, illustrating the risk of indiscriminate aggregation. 
We note that LSE-Tar and LSE-All produce nearly identical performances, which is attributed to the structural characteristics of the partial functional linear model. Although the parametric coefficient $\beta^{(m)}$ is shared globally, the domain-specific nonparametric coefficients $\gamma^{(m)}$  preserve sufficient flexibility, resulting in prediction performance close to the target-only estimation. 

We further examine the relative MSPE within each replication, defined as the ratio of the MSPE of each competing method to that of TL-PFLMA.
The corresponding boxplots are reported in Figure~S3 of
Subsection~S4.4 of the supplementary material. 
The relative MSPE distributions are generally centered
above one, indicating that TL-PFLMA achieves lower prediction errors in most replications and exhibits reliable performance advantages over the competing methods.

The detailed weight allocations are reported in Table~S5 of
Subsection~S4.4 of the supplementary material, together with the
corresponding transfer-network visualization in Figure~S5.
The results reveal clear adaptive transfer patterns:
Pfalz borrows most heavily from GPWR; when RV serves as the target, the weights are distributed more evenly across domains; and when GPWR is the target, the weight is concentrated primarily on Pfalz. 
These results illustrate that TL-PFLMA adaptively adjusts source contributions according to their predictive
relevance to the target domain.

\section{Conclusion}
This work develops a partial-transfer model averaging framework for prediction with scalar and functional covariates across heterogeneous domains. By combining spectral decomposition with a separation of transferable parametric information and domain-specific functional variation, the proposed method constructs source-assisted predictors that are adaptively combined by cross-validation. Accounting explicitly for functional truncation and its asymmetric effects on source fitting and target prediction, we establish asymptotic optimality under target-model misspecification and weight consistency under correct specification. Simulations and the wine data analysis show that the proposed method outperforms competing model selection, model averaging, and transfer learning approaches.

Several directions remain open for future research. First,  accommodating heterogeneous model structures across different data sets is of significant practical interest. 
Second, transferring the shared information within the functional components themselves is a highly appealing topic. 
A direct and intuitive strategy would be to transfer the estimated coefficients of the functional components. The CV criterion would remain valid, but the theoretical analysis would require additional conditions ensuring that informative source models share both parametric and functional similarity with the target. 
Finally, although the proposed framework allows the truncation number $q_j^{(m)}$ to differ across domains, we use a common truncation level across all domains for simplicity. A practically important extension is therefore to develop a data-driven procedure that selects $q_j^{(m)}$ separately for each domain. The theoretical analysis of such domain-specific truncation selection remains an interesting direction for future research.

\section*{Supplementary Material}

The online supplementary material contains the following.
Section~S1 presents the complete algorithmic procedure for TL-PFLMA.
Section~S2 provides explanatory notes on the regularity conditions.
Section~S3 contains the technical proofs of the theoretical results.
Section~S4 reports additional simulation and real-data results.
\par

\if1\anon
\fi

\bibhang=1.7pc
\bibsep=2pt
\fontsize{9}{14pt plus.8pt minus .6pt}\selectfont

\bibliographystyle{statisticasinica}
\bibliography{references}

\end{document}